\documentclass[a4paper, superscriptaddress, nofootinbib, amsmath, amssymb, amsfonts, aps, prapplied, showkeys, longbibliography, reprint, onecolumn]{revtex4-2}

\usepackage{graphicx}
\usepackage{dcolumn}
\usepackage{bm}
\usepackage{caption}
\usepackage{subcaption}
\usepackage[capitalise]{cleveref}
\usepackage{booktabs}
\usepackage{multirow}
\usepackage{array}

\newcommand{\ts}{\textstyle}
\newcommand{\ds}{\displaystyle}
\newcommand{\nn}{\nonumber}
\newcommand{\x}{ \vec{x} }
\newcommand{\y}{ \vec{y} }
\newcommand{\Ei}{\vec{E}^{\, imp}}
\newcommand{\Ao}{\text{\textup{\AA}}}
\newcommand{\E}{ \mathcal{{E}} }

\usepackage{booktabs}
\usepackage{tikz}

\newcommand{\ThSketch}[1]{%
  \begin{tikzpicture}[
    x=1mm,y=1mm,baseline=-0.7ex,
    line cap=round,line join=round,
    Finterstitial/.style={draw=blue!65!black,fill=blue!65},
    VF/.style={draw=blue!65!black,fill=white!65},
    thorium/.style={draw=orange,fill=orange!75},
    VCa/.style={draw=red,fill=white!85}
  ]
    #1
  \end{tikzpicture}%
}
\newcommand{\ThSite}[1]{\filldraw[thorium] #1 circle (0.85);}
\newcommand{\ThFArm}[2]{%
  \draw[blue!65!black] #1 -- #2;
  \filldraw[Finterstitial] #2 circle (0.55);
}
\newcommand{\ThCaArm}[2]{%
  \draw[orange!65!black] #1 -- #2;
  \filldraw[VCa] #2 circle (0.85);
}
\newcommand{\ThVFArm}[2]{%
  \draw[blue!65!black] #1 -- #2;
  \filldraw[VF] #2 circle (0.55);
}
\newcommand{\ThSingle}[1]{%
  \ThSketch{#1\ThSite{(0,0)}}%
}

\begin{document}

\preprint{APS/123-QED}

\title{\textbf{$^{229}$Th Nuclear Transition in CaF$_2$: Inhomogeneous Broadening, \\ Linear Quadrupole Stark Effect and Site Symmetry Identification
} 
}%

\author{Alexey~A.~Radkevich}
 \email{radkevichaa@lebedev.ru}
 \affiliation{Lebedev Physical Institute, Russian Academy of Sciences, Moscow 119991, Russia}
\author{Sviatoslav~D.~Krasin}%
\affiliation{Lebedev Physical Institute, Russian Academy of Sciences, Moscow 119991, Russia}
\affiliation{Moscow Institute of Physics and Technology, Dolgoprudny, Moscow Region 141700, Russia}
\author{Olga~V.~Khronusova}
\affiliation{Lebedev Physical Institute, Russian Academy of Sciences, Moscow 119991, Russia}
\affiliation{Moscow Institute of Physics and Technology, Dolgoprudny, Moscow Region 141700, Russia}
\author{Nikita~O.~Zhadnov}
\email{nik.zhadnov@gmail.com}
\affiliation{Lebedev Physical Institute, Russian Academy of Sciences, Moscow 119991, Russia}

\date{\today}

\begin{abstract}
Solid-state nuclear clocks based on $^{229}$Th-doped CaF$_2$ are limited by the host crystal: each quadrupole line is inhomogeneously broadened to tens or hundreds of kilohertz, far above the natural linewidth, with a width linear in thorium concentration $\bar n$. Which defects cause this broadening, and which thorium site carries the clock signal, remain open questions. We develop an analytical theory of the nuclear transition line shape in weakly doped crystals which accounts for defect-induced random electric field and strain, and show that the outcome is governed by the site symmetry. Our analysis disfavors charge defects which induce a line broadening inconsistent with experiment, and suggests that centrosymmetric sites exhibit smaller line widths due to a suppressed sensitivity to electric field perturbations. We develop a theory of linear quadrupole Stark effect in external electric field and applied stress and demonstrate that it induces further splitting, providing extensive information about the site symmetry. Our results can be directly verified in modern experiments and will allow one to identify the observed defects.

\end{abstract}

\maketitle

\section{Introduction}
The isomeric state of $^{229}$Th at about $8.4\,$eV ($148.4\,$nm) is the only known nuclear excitation accessible to tabletop lasers \cite{kroger1976features,helmer1994excited,tkalya1996processes,von2020229}.
Its unusually low energy, narrow natural linewidth, and reduced sensitivity to external electric and magnetic perturbations make it an exceptional frequency reference, superior to the clock transitions within the electron shell \cite{peik2003nuclear}. 
A key advantage of this transition is that the narrow nuclear resonance survives when a large number of thorium nuclei are embedded into a wide-band-gap crystal lattice. Thorium-doped crystals can thus replace atom or ion traps and eliminate the need for laser cooling: recoil and first-order Doppler shifts are suppressed in the Lamb–Dicke regime, while the coupling of the nucleus to its environment remains much weaker than for electronic transitions in solids.
At the same time, the solid-state approach provides an enormous density of atomic references, $\sim 10^{18}$~cm$^{-3}$, and a compact setup that requires neither vacuum chambers nor
cooling lasers: a single laser suffices for spectroscopy.
Within the last three years, the field has progressed from the first laser excitation \cite{tiedau2024laser,elwell2024laser} to resolved quadrupole spectroscopy with a VUV frequency comb \cite{zhang2024frequency}, continuous-wave absorption spectroscopy \cite{morawetz2026continuous}, and, most recently, operation of a nuclear clock stabilized to a resolved transition in $^{229}$Th:CaF$_{2}$ \cite{toscani2026thorium,huang2026nuclear,wang2026solid}.

The construction of a solid-state nuclear clock requires two key ingredients: a target containing $^{229}$Th nuclei and an ultrastable laser source at a wavelength of $148\,$nm. On the laser side, narrow-band radiation at this wavelength is now available from high-harmonic generation of a femtosecond frequency comb in a noble gas \cite{zhang2022tunable}, resonant four-wave mixing in cadmium vapor \cite{xiao2026proposal,xiao2026continuous}, and second-harmonic generation in nonlinear crystals \cite{lal2025continuous,vasilyev2026record,subramanian2026high}, so the source is no longer the main limitation, although further miniaturization remains desirable.

The target side has progressed in parallel: the methods for growing CaF$_2$ \cite{beeks2023growth,beeks2024optical} and LiSrAlF$_6$~\cite{elwell2024laser} VUV-transparent crystals doped with $^{229}$Th have been developed. However, the nuclear resonance in these crystals is broadened to tens or hundreds of kilohertz, far above its radiative width of $\approx 0.25$~mHz (Table~\ref{tab:mechanisms}). At this stage, the achievable clock fractional frequency instability of $>5\times10^{-13}/\sqrt{\tau/s}$  \cite{toscani2026thorium,huang2026nuclear,wang2026solid} is limited not by the probe laser but by the width and shifts of the nuclear resonance itself, i.e., by the host material.

The principal mechanisms of shift and broadening of the $^{229}$Th nuclear transition line in CaF$_{2}$, together with estimates of their magnitude, are summarized in Table~\ref{tab:mechanisms}. In a different crystalline environment, the mechanisms of shift and broadening will remain the same, but some will change in value.

\begin{table*}[t]
\caption{Mechanisms of broadening and shift of the $^{229}$Th nuclear transition in Th:CaF$_2$.
Frequencies are ordinary (not angular); widths are FWHM. $T$ is the crystal temperature,
$\bar n$ is the thorium concentration. Entries marked $\dagger$ are measured, the rest are estimates.}
\label{tab:mechanisms}
\begin{ruledtabular}
\begin{tabular}{>{\raggedright\arraybackslash}p{0.21\textwidth}
                >{\raggedright\arraybackslash}p{0.19\textwidth}
                >{\raggedright\arraybackslash}p{0.18\textwidth}
                >{\raggedright\arraybackslash}p{0.18\textwidth}
                >{\raggedright\arraybackslash}p{0.09\textwidth}}
Mechanism & Shift & Width & Dependence on $T$, $\bar n$ & Ref. \\
\hline
\multicolumn{5}{l}{\emph{Homogeneous broadening and uniform shifts}}\\
Radiative decay of the isomer & --- & $\approx 0.25$~mHz ($\tau = 641$~s)$^\dagger$
  & set by host refractive index & \cite{zhang2024frequency} \\
Second-order Doppler effect & $\approx -1$~Hz/K & $\sim 0.3$~kHz at 300~K
  & width $\propto T$ & \cite{kazakov2012performance} \\
Magnetic dipole coupling to $^{19}$F spins & --- & 0.1--0.25~kHz, depends on quadrupole component 
  & $T$-independent & \cite{kazakov2012performance} \\
Phonon modulation of the EFG & --- & 5--100~Hz at 300~K
  & $\propto T^2$ & \cite{kazakov2012performance} \\
Isomer (monopole) shift & common to all lines, 0.3--1~GHz & ---
  & $\approx 5$~kHz/K$^\dagger$ & \cite{kazakov2012performance,li2026origin} \\
Mean EFG at the Th site & splitting into 5 lines spread over $\approx 400$~MHz$^\dagger$; set by the defect configuration & ---
  & a few MHz between 150 and 293~K$^\dagger$, line-dependent & \cite{zhang2024frequency,hiraki2026laser,li2026origin} \\
\hline
\multicolumn{5}{l}{\emph{Static disorder (inhomogeneous)}}\\
EFG disorder from Th dopants & not observed & 18--48~kHz per $10^{18}$~cm$^{-3\,\dagger}$, depends on quadrupole component
  & $\propto \bar n$, $T$-independent & \cite{ooi2026frequency,li2026origin} \\
EFG disorder of the host crystal & --- & 24--91~kHz, depends on quadrupole component
  & $\bar n$-independent & \cite{li2026origin} \\
\end{tabular}
\end{ruledtabular}
\end{table*}

\begin{figure}[t]
\includegraphics[width=0.6\columnwidth]{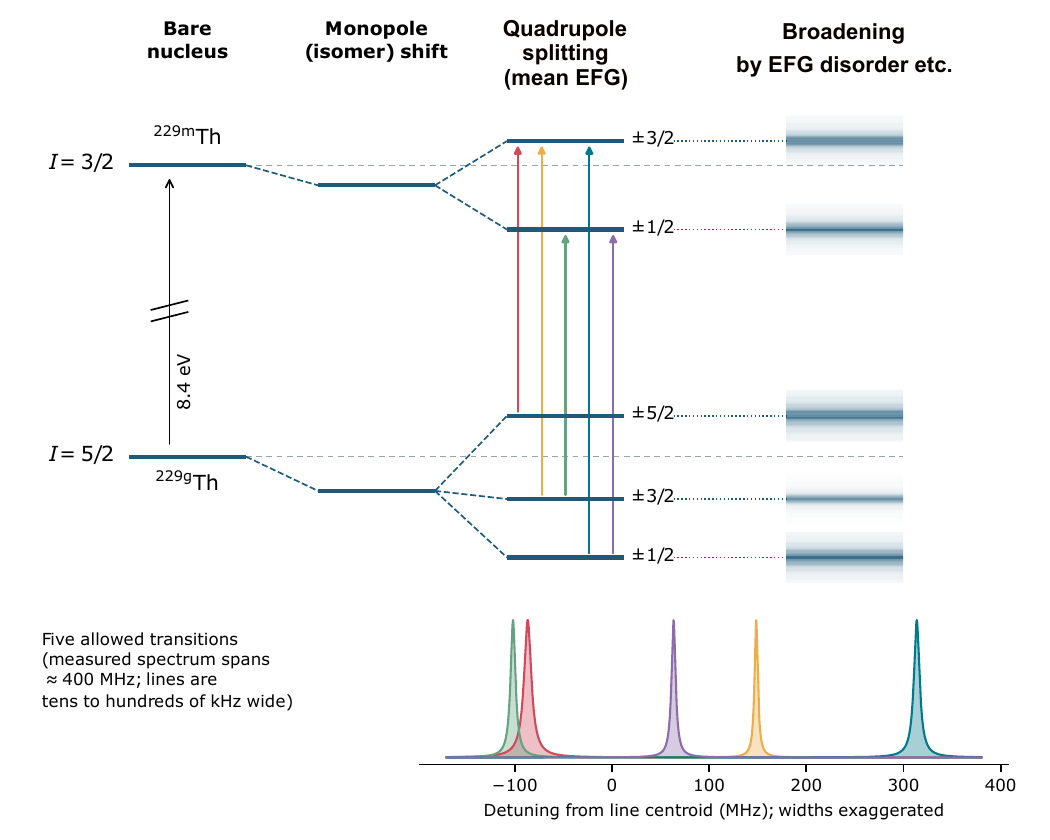}
\caption{Nuclear levels of $^{229}$Th in a crystal (schematic). The electron density
at the nucleus shifts the ground and isomeric states differently (monopole, or isomer,
shift); the mean electric field gradient (EFG) at the thorium site splits them into
Kramers doublets, giving five allowed transitions; static disorder of the EFG smears
each sublevel and broadens the lines by different amounts.}
\label{fig:levels}
\end{figure}

The level structure of a thorium nucleus in a crystal lattice is sketched in Fig.~\ref{fig:levels}. The mean EFG at the thorium site ($V_{zz}\approx109$~V/\AA$^2$~\cite{zhang2024frequency}) splits both nuclear states into doublets, and the five allowed transitions span about 400~MHz. The measured linewidths lie between tens and hundreds of kHz, one to two orders of magnitude above the homogeneous estimates of Table~\ref{tab:mechanisms}. Systematic studies~\cite{ooi2026frequency,li2026origin} have established that (i)~the linewidth is independent of temperature, although the line centers move by up to several MHz between 150 and 293~K, each line with its own temperature coefficient~\cite{higgins2025temperature}; (ii)~the linewidth grows linearly with the thorium concentration and extrapolates to a finite value at zero doping, whereas the line centers show no measurable concentration dependence; (iii)~the linewidth differs markedly among the quadrupole components; (iv)~ Lorentzian better describes the lines than Gaussian or Voigt profiles. These observations point to static, defect-induced disorder of the EFG as the dominant broadening mechanism \cite{li2026origin}, but leave open which defects might produce it.
This question is not trivial, because thorium enters CaF$_2$ in several still disputed configurations (Sec.~\ref{sec:defects}). 
The excess charge of Th$^{4+}$ on a Ca$^{2+}$ site is compensated by two F$^-$ ions, which may occupy nearest interstitial sites at $90^\circ$ (a configuration commonly called O$_{3v}$), $180^\circ$ (O$_{4v}$) to each other or even form a trihedron (C$_{3v}$), more distant sites, or may be absent altogether from the vicinity of the thorium; two thorium ions may also occupy nearby cation sites and share the compensating fluorides (D centers). The configurations differ in three respects: (i)~whether the charge compensation is local, so that the complex is neutral and acts at large distances as an electric dipole (O$_{3v}$, C$_{3v}$) or higher multipole (O$_{4v}$), or non-local, so that it acts as a net charge; (ii)~whether the thorium site retains an inversion center (O$_{4v}$ and the uncompensated cubic site) or not (O$_{3v}$ and most other configurations); (iii)~whether the EFG at the thorium site is axially symmetric (O$_{4v}$, a single nearby F$^-$) or not (O$_{3v}$); the deviation from axial symmetry is quantified by the asymmetry parameter $\eta$, measured to be $\approx0.59$ for the site observed in~\cite{zhang2024frequency}. Several sites have indeed been observed: laser M\"ossbauer spectroscopy resolves four thorium sites with distinct EFG parameters~\cite{hiraki2026laser}, one of which (Site~1, referred to below as the O-center) shows no resolved quadrupole splitting, and x-ray absorption indicates compensation by nearby interstitial fluorines~\cite{takatori2025characterization}. The assignment of these sites remains debated. 
A thorium dimer with non-local compensation was favored for the clock-active site in Ref.~\cite{li2026origin}, whereas Ref.~\cite{rehn2026defect} argues for local fluoride compensation. A recent first-principles survey~\cite{wang2026identificationthoriumdefectsites} assigns the clock site to a third-nearest-neighbour dimer (D$_{211}$), while another study~\cite{li2026th4ionclusterstructures} finds several dimer compensation schemes nearly degenerate in energy. The O-center poses a puzzle of its own: a strictly cubic site should exhibit a disorder-induced doublet~\cite{derevianko2026disorder}, and a resolved quadrupole structure appears upon cooling~\cite{pimon2026thermalcollapsedynamicalnarrowing}, which suggests dynamic averaging between orientations of a locally compensated defect~\cite{wang2026identificationthoriumdefectsites}. Because these assignments rest largely on comparing measured EFGs with first-principles values, a criterion based on site symmetry alone is desirable.

Existing models of the linewidth~\cite{li2026origin} describe each defect as a source of an EFG perturbation that decays as $R^{-3}$, through either the gradient of its Coulomb field or the strain it creates, and do not distinguish thorium sites by their symmetry. Yet it has long been known from nuclear quadrupole resonance that at sites lacking an inversion center, the quadrupole splitting responds linearly to a uniform electric field~\cite{armstrong1961linear,kushida1961shift}. The symmetry of the thorium site may therefore change how defect fields broaden and shift the nuclear lines.

Here, we develop a theory of the defect-induced shift and broadening of the $^{229}$Th nuclear transition that accounts for the symmetry of the thorium site and the nature of the surrounding defects. We show that the line shape and the concentration scaling of the linewidth depend on whether the site possesses an inversion center and whether the perturbing defects carry an uncompensated charge, an electric dipole moment, or only an elastic dipole. 
Comparing these cases with the observed line shapes and their concentration dependence constrains the assignment of the clock site and singles out centrosymmetric sites as candidates for narrower lines. 
We examine the effect of applied external electric field and stress and find that they both lead to linear quadrupolar Stark effect (eLQSE and sLQSE, depending on the cause) which provides extensive information about the Th environment symmetry and allows one to distinguish between different defects.

The paper is organized as follows. Section~\ref{sec:defects} describes thorium defects in CaF$_2$. Section~\ref{sec:field} derives the local field perturbation by point defects, Sec.~\ref{sec:lineshape} the resulting line shapes, and Sec.~\ref{sec:external} the line splitting in external fields. Section~\ref{sec:discussion} discusses the implications for site assignment and clock targets.

\section{$\text{Th}^{4+}$ defects in $\text{CaF}_2$}
\label{sec:defects}

\begin{figure}[h]
\includegraphics[width=0.4\columnwidth]{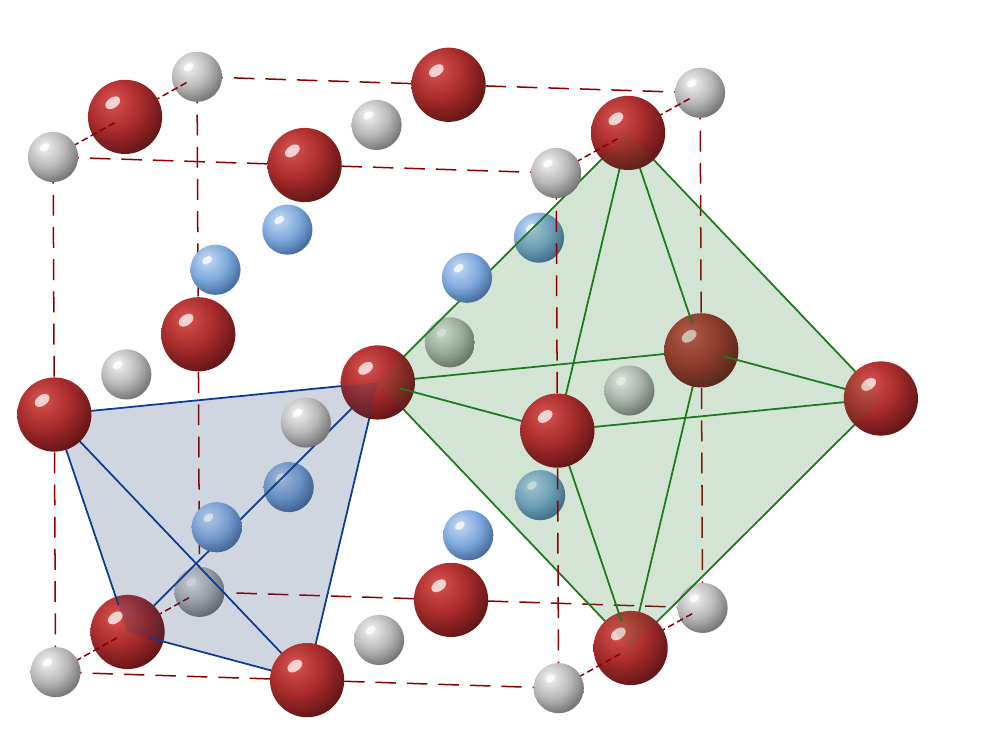}
\caption{CaF$_2$ crystal lattice. Ca$^{2+}$ (red) form a FCC lattice with a conventional unit cell being a cube with $a = 5.45$\AA\ containing 4 Ca$^{2+}$ ions and 8 F$^-$ ions. F$^-$ ions  (blue) occupy centers of tetrahedral voids and form a simple cubic lattice. Grey spheres represent interstitial sites located in centers of octahedral voids.}
\label{fig:lattice}
\end{figure}

CaF$_2$ crystal has a face-centered cubic structure (Fig. \ref{fig:lattice}) with lattice constant $a=5.45 \ \AA$ with calcium occupying the lattice sites and fluorine ions occupying the centers of tetrahedral voids in between (blue lines in Fig. \ref{fig:lattice}). There are also empty octahedral voids whose centers provide interstitial sites suitable for fluorine ions to hop at (green lines in Fig. \ref{fig:lattice}). The presence of interstitial sites makes F$^-$ ions sufficiently mobile at elevated temperatures, so that throughout the process of annealing they can move freely inside the sample and relax to the energetically favorable positions upon cooling \cite{beeks2023growth}. At the same time, interstitial sites are unavailable for calcium ions.

Thorium ions incorporated into the CaF$_2$ crystal lattice act as defects within it. In $^{229}$Th:CaF$_{2}$ a thorium substitutes a calcium ion. Since the Th$^{4+}$ ion carries a charge of 4, whereas the Ca$^{2+}$ ion carries only 2, the fluorine ions tend to compensate for this excess charge. There are 6 nearest and 8 second-nearest interstitial sites around the Th$^{4+}$ ion at which extra F$^-$ ions can reside; these are marked in gray in Fig. \ref{fig:lattice}.

\begin{figure}[htbp]
    \centering
    \begin{subfigure}[h]{0.2\textwidth}
        \centering
        \includegraphics[width=\textwidth]{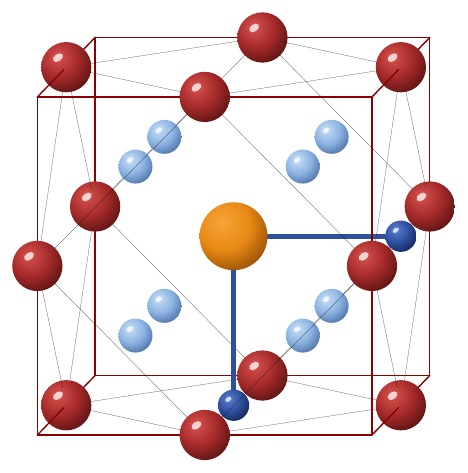}
        \caption{O$_{3v}$}
        \label{o3v_pic}\label{fig:O_3V}
    \end{subfigure}
    \hfill
    \begin{subfigure}[h]{0.2\textwidth}
        \centering
        \includegraphics[width=\textwidth]{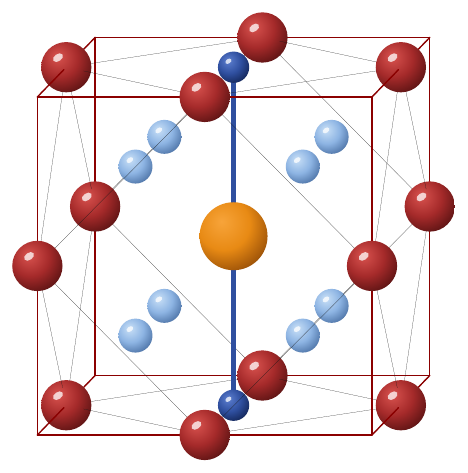}
        \caption{O$_{4v}$}
        \label{o4v_pic}\label{fig:O_4V}
    \end{subfigure}
    \hfill
    \begin{subfigure}[h]{0.2\textwidth}
        \centering
        \includegraphics[width=\textwidth]{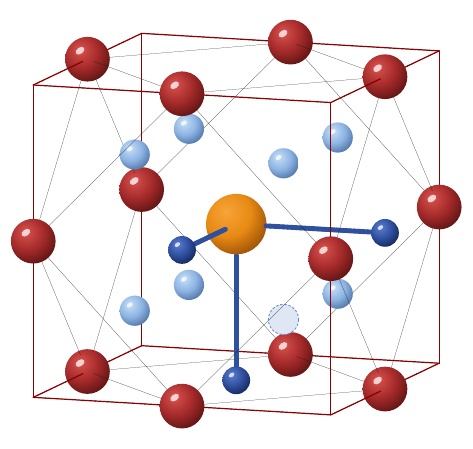}
        \caption{$C_{3v}$. A defect with three interstitial fluorines and a missing lattice $F^-$ in between.}
        \label{fig:C_3v}
    \end{subfigure}
    \hfill
    \begin{subfigure}[h]{0.2\textwidth}
        \centering
        \includegraphics[width=\textwidth]{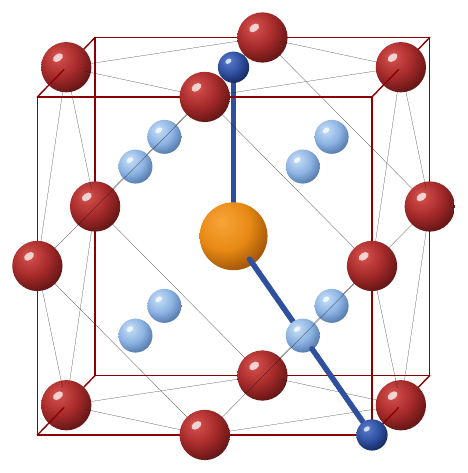}
        \caption{$O^{1-2}_{obtuse}$ with mixed first-second neighbour compensation. A related $O^{1-2}_{acute}$ configuration involves the opposite second-neighbor site.}
        \label{far_compens_pic}\label{fig:O_1-2}
    \end{subfigure}
    \hfill
    \begin{subfigure}[h]{0.2\textwidth}
        \centering
        \includegraphics[width=\textwidth]{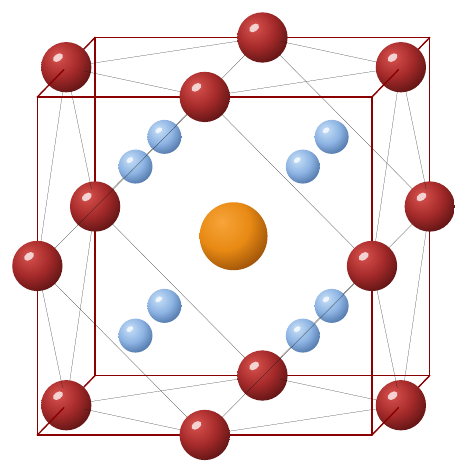}
        \caption{O$_h$. A plain thorium inclusion with a distant charge compensation by far F$^-$.}
        \label{fig:O_h}
    \end{subfigure}
    \hfill    
    \begin{subfigure}[h]{0.2\textwidth}
        \centering
        \includegraphics[width=\textwidth]{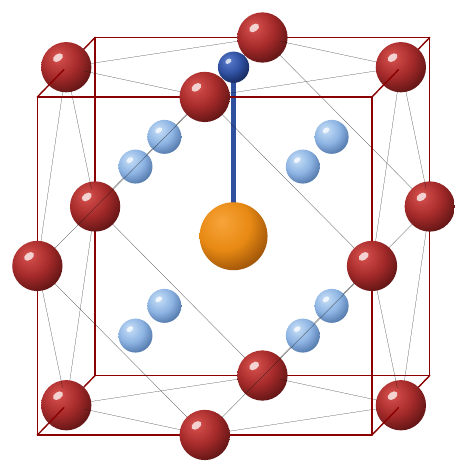}
        \caption{$O^1$. Defect with partial charge compensation by a single nearby interstitial $F^-$.}
        \label{fig:O_1}
    \end{subfigure}
    \hfill
    \begin{subfigure}[h]{0.2\textwidth}
        \centering
        \includegraphics[width=\textwidth]{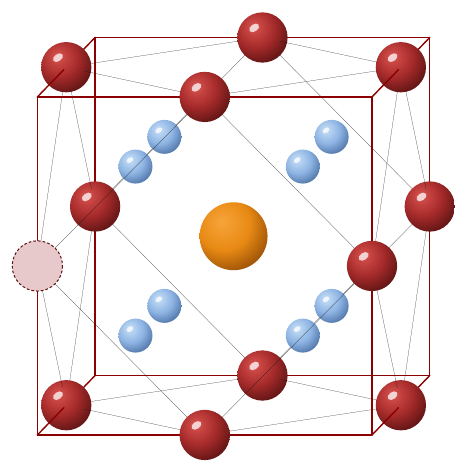}
        \caption{$O$-$V_{ca}$. Defect with a nearby calcium vacancy. Expected to have a large formation energy.}
        \label{O-V_C}
    \end{subfigure}
    \hfill
    \begin{subfigure}[h]{0.29\textwidth}
        \centering
        \includegraphics[width=\textwidth]{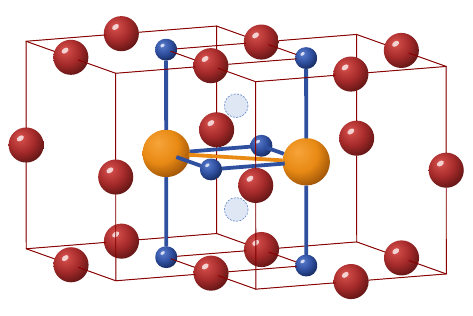}
        \caption{D$_{2v}$ defect -- the maximally symmetric compensation scheme with two mirror planes. Other representatives, except one, are not symmetric upon interchanging Th ions.}\label{fig:D_2v}
    \end{subfigure}
    \hfill
    \begin{subfigure}[h]{0.32\textwidth}
        \centering
        \includegraphics[width=\textwidth]{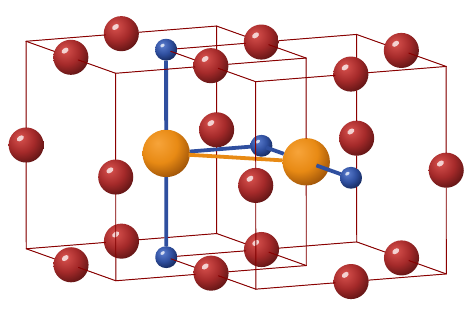}
        \caption{A representative of a D$_s$ family with a single $(001)$ mirror plane. Has 2 equivalent configurations, the other one being the reflection from the $(\bar{1}10)$ plane. This class also includes defects with a $(\bar{1}10)$ mirror plane.}\label{fig:D_s}
    \end{subfigure}
    \hfill
    \begin{subfigure}[h]{0.32\textwidth}
        \centering
        \includegraphics[width=\textwidth]{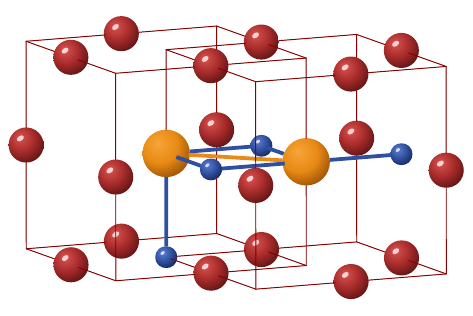}
        \caption{D$_1$-center. Has 4 equivalent configurations provided by reflections from $(001)$ and $(\bar{1}10)$ planes.}\label{fig:D1}
    \end{subfigure}
    \hfill
    \begin{subfigure}[h]{0.32\textwidth}
        \centering
        \includegraphics[width=\textwidth]{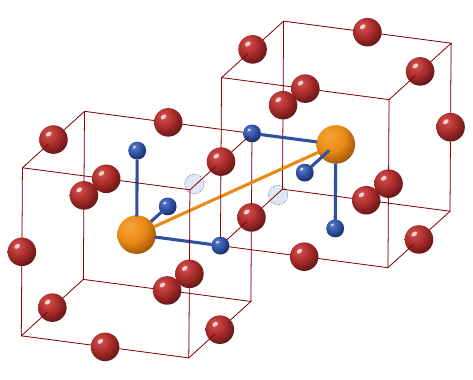}
        \caption{$D_{211}$ -- third-nearest neighbor $Th$, each with a trigonal arrangement of $F^-$ similar to C$_{3v}$, proposed in \cite{wang2026identificationthoriumdefectsites}. }\label{fig:D_211}
    \end{subfigure}    
    \caption{Th defects discussed in the paper. Here Th substitutions are in orange, interstitial sites filled by F$^-$ are in dark blue, F$^-$ of the regular lattice are in blue and the displaced (missing) F$^-$ from the regular lattice are in pale transparent blue. All configurations are depicted in a way which reveals their symmetry, while the true equilibrium positions of atoms undergo a symmetry-preserving relaxation.}
\end{figure}

Full compensation of the excess charge requires two F$^-$ ions. There are 2 ways to put 2 F$^-$ ions in the nearest interstitial position:
at a 90$^\text{o}$ angle to each other (the O$_{3v}$ defect in Fig. \ref{fig:O_3V}) or directly opposite each other (the O$_{4v}$ defect in Fig. \ref{fig:O_4V}). Another option is to put 3 ions at adjacent interstitial sites at a cost of removing one fluorine ion from the regular sublattice (C$_{3v}$ in \cref{fig:C_3v}). A compensation involving next-to-nearest sites (\cref{fig:O_1-2}) or distant sites (\cref{fig:O_1,fig:O_h}) is possible with the latter option providing distant charge compensation. Of particular importance is $O_h$ configuration since it is one of the potential candidates for the role of the O-center observed in \cite{takatori2025characterization,hiraki2026laser}. We also take into account D centers, in which two Th atoms occupy neighboring Ca sites (\cref{fig:D1,fig:D_s,fig:D_2v}). While there is a multitude of possibilities for charge compensation schemes (210 only for the first neighbor interstitials, 72 non-equivalent), the nearest neighbor D-centers belong to one of 3 distinct symmetry classes, each having similar properties (see \cref{Tab:DefectSymmetries}). Another recent finding we consider is a $D_{211}$ defect formed by 2 Th substitutions in the third-nearest positions, depicted in \cref{fig:D_211}. 

It is important to pay attention to the method of production of Th:CaF$_2$ samples, because it influences the types of defects. The samples are made of CaF$_2$ crystals and a CaF$_2$:PbF$_2$:ThF$_4$ impurity, where PbF$_2$ is used as an oxygen and water vapor absorber. The mixture with thorium is introduced into the CaF$_2$ crystal, and then one part of the crystal is melted (the other part remains solid to preserve the crystal structure). This process takes around twenty hours. During this process, some fluorine atoms are lost and the crystal becomes opaque to UV light, so after melting, the sample is annealed in a CF$_4$ atmosphere for one hour. It is important that at the annealing temperature, while Ca$^{2+}$ and Th$^{4+}$ remain frozen, the mobility of fluorine ions is high enough for F$^-$ to move freely. Therefore, the sample production process implies the relaxation of fluorines to thermodynamically favorable positions. Annealing is necessary to obtain a UV-transparent crystal, as unrelaxed itinerant fluorine ions are associated with various color centers.

Thorium atoms are considered frozen at their initial sites after crystallization since they are unable to occupy interstitial sites. Interestingly, experimental studies typically report spectroscopy of D-centers~\cite{li2026origin,wang2026identificationthoriumdefectsites} (\cref{fig:D_2v,fig:D_s,fig:D1,fig:D_211}). If the concentration $\bar{n}$ of Th atoms is sufficiently low (experimental values are typically $10^{17} - 10^{20}$ cm$^{-3}$), the probability for a randomly distributed $Th$ ion to have another $Th$ among its 12 nearest cation neighbors is $12\bar{n}/n_{Ca} \approx 4.9\, \bar{n}/10^{22}cm^{-3} $ and thus relatively small. However, the known tendency of impurities in fluorides to clusterization (see \cite{hamers1982defect,hiraki2026laser}) may raise the fraction of dimers in the crystal. The main reason for attributing the observed lines to a dimer is that the experimentally measured EFG values are closer to those for a $D$-center than to those of the $O_{3v}$-center, according to numerical DFT simulations, see \cite{hiraki2026laser}. Other studies attribute these lines to O$_{3v}$ centers, see \cite{rehn2026defect}. It is, therefore, important to provide a recipe to distinguish between the defect types based on their symmetry instead of the particular values of EFG (subject to potential inaccuracies of numeric simulations). It is also desirable to find the best nuclear clock target and provide a way to differentiate it from the many other defect types.

\label{fig:all}

\section{Local field disruption by point defects}
\label{sec:field}

We will be interested in the low-doping limit (small average concentration of thorium atoms $\bar{n}$) as the goal is to achieve a lower inhomogeneous broadening of the nuclear transition. In this limit, the distance between the thorium impurities constitutes many lattice periods, and the locations of the thorium defects are uncorrelated. At small concentrations, the statistics of defects is Poissonian with
\begin{equation}
    \left\langle
{\rm e}^{\ts \int d\vec{x} a(\vec{x})n(\vec{x})}
    \right\rangle
    = {\rm e}^{\ts \bar{n}\int d\x \left({\rm e}^{a(\x)} - 1\right)
    },\label{Poissonian}
\end{equation}
where $n(\x) = \sum\limits_{\vec{R}_i} \delta(\x - \vec{R}_i)$ is the coordinate-dependent concentration of thorium impurities located at $\vec{R}_i$ and $a(\x)$ is an arbitrary function. The concentration $n(\x)$ is a random variable whose whole statistics is encoded in relation (\ref{Poissonian}) with a single parameter $\bar{n} = \langle n(\x)\rangle$. The simultaneous presence of defects of different types labeled by $s$ can be accounted for by introducing separate distributions with their own $\bar{n}^s$, we will assume all the defect species to have Poissonian statistics. The overall doping level is a parameter controlled by the composition of the crystal while the ratios between $\bar{n}^s$ depend on the exact conditions of crystal growth and may be altered by temperature treatment. 

We also consider the case of a finite density of $Th^{4+}$ defects with a long-distance charge compensation (no $F^-$-ions in the immediate vicinity) since they are suspected to represent $O$-centers observed in several experiments \cite{morawetz2026continuous,wang2026solid}. We achieve charge neutrality by introducing isolated compensating $F^-$-ions randomly distributed over the lattice with the average concentration $\bar{n}_F = 2 \bar{n}$. In this case,
\begin{equation}
    \left\langle
    {\rm e}^{\ts \int d\vec{x}\, a(\vec{x}) \rho(\x)}
    \right\rangle = 
    \left\langle
{\rm e}^{\ts e\int d\vec{x}\, a(\vec{x})(2n_{Th^{4+}}(\vec{x}) - n_{F^-}(\x))}
    \right\rangle
    = {\rm e}^{\ts \bar{n}\int d\x \left({\rm e}^{2ea(\x)} + 2 {\rm e}^{-ea(\x)} - 3\right)
    },\label{Uncompensated_statistics}
\end{equation}
where $\rho(x)$ is the charge density resulting from both extra $2+$ charge of Th$^{4+}$ and F$^-$. One may consider any other distribution of charged defects and obtain $\left\langle
    {\rm e}^{\ts \int d\vec{x}\, a(\vec{x}) \rho(\x)}
    \right\rangle = {\rm e}^{\ts \int d\x \sum\limits_s\bar{n}_s\left({\rm e}^{Z_s e a(\x)}-1\right)
    }$ where the overall charge neutrality ensures a vanishing first moment.

The defects are far from each other, therefore, the disruption of the local field due to a neighbouring defect is much smaller than the bare crystal field (by a power of $\bar{n}^{1/3}a$), allowing us to neglect defect-defect interactions and consider the disruptions additive. If we assume that a single defect at $\vec{R}_i$ produces a distortion of electric field given by $\vec{E}^{imp}(\x - \vec{R}_i)$ at a point $\x$, then the total field distortion due to impurities is 
\begin{equation}
\delta \vec{E}(\vec{x}) = \sum\limits_i \Ei(\vec{x} - \vec{R}_i) = \int d\vec{y}\, \Ei(\vec{x} - \vec{y})\, n(\vec{y}).
\end{equation}
This function fluctuates wildly at a scale of the lattice period, and we need to know the local field distortion at the position of the thorium nucleus. This task can be handled by utilizing the linearity and additivity of the distortion in our limit and macroscopic properties of the crystal.

Non-magnetic point defects distort the local field via two mechanisms: by electric field and by elastic distortion of the lattice which induces additional field distortion \cite{stoneham1969shapes}. We will treat them separately. 

\subsection{Elastic deformation}
An insertion of a Th$^{4+}$ ion along with 2 F$^-$ ions necessary for the charge compensation distorts the lattice due to a mismatch between the ionic radii of thorium and calcium, as well as the need to incorporate 2 additional fluorine ions. Near the insertion, the lattice distortion is a wildly fluctuating irregular function, however, at longer distances it assumes a simple form \cite{clouet2018elastic} with the atomic displacements $\vec{u}(x)$ smooth on the scale of a unit cell, independent of the atom species and given by
\begin{equation}
{u}_a(\x) = \frac{h_{abc}(\hat{x})P_{bc}} {K|\x|^2}\label{elastic_displacement}
\end{equation}
with $P_{ab}$ being the defect's dipole elastic tensor, $\hat{\x} = \x/|\x|$, $K$ being the bulk modulus and $h_{abc}(\hat{x})$ being a dimensionless angle-dependent tensor expressed in terms of the elastic Green's function and specified in the App.\ref{App:Elatsic}. This long-range behavior essentially describes anisotropic expansion of the lattice caused by the insertion and in a cubic crystal yields the total volume change of $\delta v = P_{aa}/3K$ \cite{clouet2018elastic}.  Different species of defects have different $P_{ab}$ which must satisfy the point symmetry of the defect. One may infer the value of $P_{ab}$ from the data on the expansion of the crystal upon doping \cite{gong2024structures} with the result $\delta v \approx 3 \Ao^3$ per one thorium atom which is just one order of magnitude smaller than the volume $v_0 \approx 40 \Ao^3$ of the primitive cell of $\rm Ca F_2$ containing one calcium atom. 

The elastic displacement (\ref{elastic_displacement}) causes an electric field gradient at the position of a (different) thorium nucleus as a consequence of the resulting changes in the nearby ions' relative positions. Now let us utilize the fact that at the average interimpurity distance $\bar{n}^{-1/3}$ this dependence is slow and perform a gradient expansion. A uniform displacement field is equivalent to a translation of the whole lattice, therefore it cannot cause any local field perturbation. The leading contribution, therefore, comes from the derivative of the displacement field, specifically, its symmetric part -- the strain tensor $\epsilon_{ab} = (\partial_a u_b + \partial_b u_a)/2$ (the antisymmetric part is responsible for rotation and drops out). As a result, the leading-order contribution to the EFG tensor $V_{ab}(\vec{R}_i)$ at the location $\vec{R}_i$ of a thorium nucleus is given by
\begin{equation}
    V_{ab} (\vec{R}_i) = \Xi_{abcd}\epsilon_{cd}(\vec{R}_i)\label{strain_EFG}
\end{equation}
with some tensor $\Xi_{abcd} \propto (1-\gamma_{\infty}){e}/{a^3}$ which respects the point symmetry group of the surroundings of the thorium nucleus with $\gamma_\infty \sim -100$ standing for the Sternheimer antishielding factor which describes the amplification of the external EFG by inner shell electrons. As a rank-4 doubly symmetric tensor, it cannot be set zero by any point symmetry group alone (i.e. it is non-zero even in a maximally symmetric completely isotropic environment). As a result, any defect species feels the strain produced by any other defect species. For the special case of an isotropic strain $\epsilon_{ab} \propto \delta_{ab}$ (which is not the case for the strain due to point defects, but which can be induced by applying pressure or as a result of thermal expansion), one can easily check that a full cubic symmetry would dictate also $V_{ab}\propto \delta_{ab}$. As a result, the quadrupolar nuclear splitting of a defect with cubic point symmetry is insensitive to a fully isotropic strain (pressure). Now, extracting $\epsilon_{cd}$ from Eq.(\ref{elastic_displacement}), one gets
\begin{equation}
    \epsilon_{ab} (\x)= \frac{l_{abcd}(\hat{\x}) P_{cd}}{K |\x|^3}\label{strain}
\end{equation}
where $l_{abcd}(\hat{\x})$ is a dimensionless even function of the direction $\hat{x}$ specified in the App.\ref{App:Elatsic}, hence $\ts V_{ab}(\x) \propto (1-\gamma_\infty)\frac{e}{a^3}\frac{\delta v}{x^3}$.

\subsection{Electric field contribution}
A thorium defect introduces a local charge distribution perturbation to the lattice.  At long distances, the resulting macroscopic (averaged over a unit cell) field is given by the lowest non-vanishing multipole moment, depending on the defect configuration. As the most energetically favourable configuration -- $O_{3v}$-center -- is a charge-compensated defect with a dipole symmetry (like the vast majority of charge compensated defects which are non-centrosymmetric) we assume the dipolar disorder to be the most important one.  Another potentially relevant possibility is charged $2+$ defects where the charge compensation occurs far from the $Th$ ion.

In a dielectric, an inserted point charge produces a macroscopic field
\begin{equation}
    \vec{E}^{macro}(\x) = \frac{e\hat{\x}}{\varepsilon|\x|^2}\label{point_charge_E}
\end{equation}
with the dielectric permittivity of $\rm CaF_2$ $\varepsilon \approx 6.8$. An isolated dipole defect produces
\begin{equation}
    \vec{E}^{macro}(\x) = \frac{3\hat{\x} (\vec{d}\hat{\x}) - \vec{d}}{\varepsilon|\x|^3}\label{poin_dipole_E}.
\end{equation}
The energy of the nuclear transition depends on the local EFG -- a highly complex function of the coordinate oscillating at a scale of the lattice period $a$ -- at the position of the thorium nucleus $\vec{R}_i$. Utilizing the fact that the macroscopic field is smooth at the scale of $a$ and its  linearity, in the leading order in $\bar{n}^{1/3}a$ we have
\begin{eqnarray}
    {E}_a(\vec{R}_i + \vec{\xi}) = \chi_{ab}(\vec{\xi}) E^{macro}_b(\vec{R}_i)
\end{eqnarray}
with a dimensionless tensor $\chi_{ab}(\vec{\xi})$ which obeys the point symmetry group at $\vec{R}_i$, is periodic with respect to the lattice translations and yields $\int d\vec{\xi} \chi_{ab}(\vec{\xi}) = \delta_{ab} $ after integration of over a unit cell. An important observation is that if the defect is centrosymmetric, then $\chi_{ab}(-\vec{\xi}) = \chi_{ab}(\vec{\xi})$. The EFG is, accordingly, given by
\begin{equation}
    V_{ab}(\vec{R}_i) = \left.\partial_a \chi_{bc}(\vec{\xi})\right|_{\vec{\xi}=0} E^{macro}_c(\vec{R}_i) = R_{abc}E^{macro}_c(\vec{R}_i)\label{noncentrosymmetric_EFG}
\end{equation}
with $R_{abc} = \left.\partial_a \chi_{bc}(\vec{\xi})\right|_{\vec{\xi}=0} \sim (1-\gamma_\infty)/a$. For a thorium nucleus in a centrosymmetric environment $R_{abc} =0$. As a result, centrosymmetric defects require us to use the next order of the gradient expansion, and the leading contribution is given
\begin{equation}
    V_{ab}(\vec{R}_i) \approx \kappa_{abcd}\partial_c \vec{E}^{macro}_d(\vec{R}_i)\propto |\x|^{-4}\label{centrosymmetric_EFG}
\end{equation}
with a dimensionless tensor $\kappa_{abcd}$ which again respects the point symmetry group at the location of a thorium nucleus. An additional power of $|\x|$ in the expression for $V_{ab}$ implies that $O_{4v}$-center are parametrically $a\bar{n}^{1/3}$ times less sensitive to the electric field contribution than non-centrosymmetric ones.

The linear shifts of the NMR frequency upon applying constant external electric field (eLQSE) \cite{armstrong1961linear,kushida1961shift} and strain (sLQSE) \cite{shulman1957nuclear,guerrier1997calibration} are experimentally established phenomena and provide a solid justification for the formulae (\ref{noncentrosymmetric_EFG},\ref{strain_EFG}). Although these studies considered NMR in the non-centrosymmetric sites of the crystal lattice (not defects), we expect the same phenomenon to appear in defects. A linear shift in the electron transition frequencies was studied in \cite{Kaplyanskii1967Noncubic}.


\section{The line shape}
\label{sec:lineshape}

\begin{figure}[h]
\includegraphics[width=0.8\columnwidth]{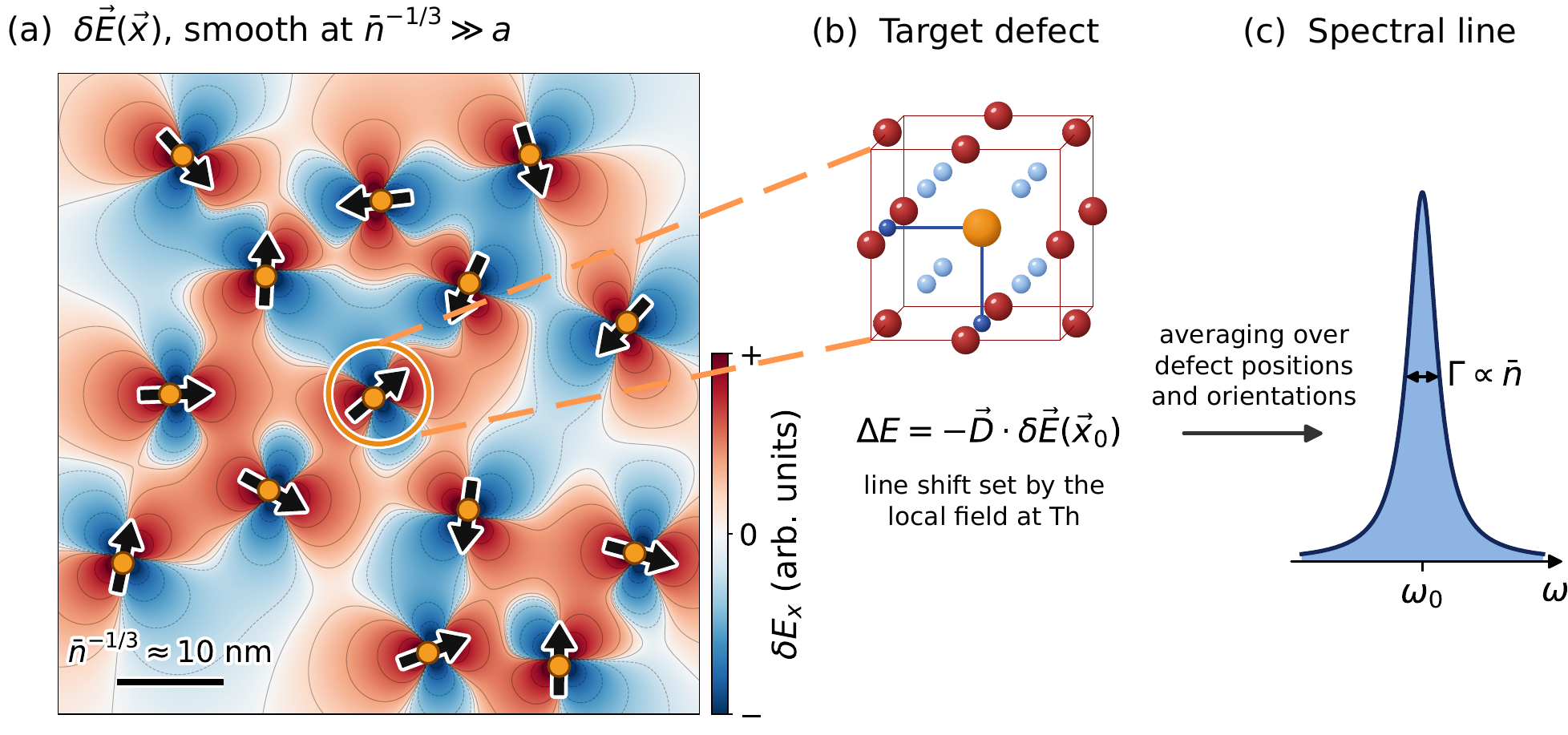}
\caption{Mechanism of inhomogeneous broadening (dipolar disorder, non-centrosymmetric target).
(a)~Randomly placed and oriented dipolar Th defects (arrows; orange dots are Th nuclei)
create an electric field $\delta\vec E(\vec x)$, smooth on the lattice scale
$a\ll\bar n^{-1/3}$.
(b)~A target defect (O$_{3v}$ shown) shifts its transition by
$\Delta E=-\vec D\cdot\delta\vec E(\vec x_0)$, Eq.~(\ref{energy_shift_electric}).
(c)~Averaging over defect positions and orientations yields a Lorentzian line of
width $\Gamma\propto\bar n$.}
\label{fig:model}
\end{figure}

Now we are ready to examine the inhomogeneous broadening by calculating the average line shape. If the nucleus is in a position without cubic point symmetry, then the main axes of the EFG tensor are determined by the immediate surroundings of the nucleus while the contribution of other defects induces a small perturbation of $V_{ab}$. The inhomogeneous broadening is, essentially, a change in the energies of both ground state multiplet (along with the spin projection) $|g,s_g\rangle$ and the excited state $|m,s_m\rangle$ which are still the nucleus's eigenstates. For the energy shift $\omega$ of a particular transition $|m,s_m\rangle \rightarrow |g,s_g\rangle$ in the presence of EFG perturbation we have
\begin{equation}
    \Delta E(\vec{R}_i) = -\frac{1}{6}\Delta Q_{ab} V_{ab}(\vec{R}_i)
    -\frac{1}{6}Ze\Delta r_Q^2 V_{aa}(\vec{R}_i)\label{DeltaE}
\end{equation}
with 
$\Delta Q_{ab}$ and $\Delta r_Q^2$
being the differences between the nuclear quadrupole moments and mean square radii between the initial and final states of the nucleus. Below we will incorporate $r_Q^2$ into $Q_{ab} \rightarrow Q_{ab} + Z_{Th}e\, r_Q^2\delta_{ab}$ for convenience and no longer assume $V{ab}$ traceless. Now, the task is to sum all the contributions from distant defects and perform the disorder averaging; the model is illustrated in Fig. \ref{fig:model}. For this purpose, it is convenient to rewrite this expression as
\begin{eqnarray}
    \Delta E^{s}(\x) = \sum\limits_{s^\prime}\int d\y\, n^{s^\prime}(\y)\, \mathcal{E}^{s s^\prime}(\x - \y)
\end{eqnarray}
where $s$ and $s^\prime$ indicate the species of the defect and
\begin{eqnarray}
    \mathcal{E}^{s s^\prime}(\x) = -\frac{1}{6}\Delta Q_{ab} V^{s s^\prime}_{ab}(\x)
\end{eqnarray} is the energy shift of a target nucleus at a defect of species $s$ caused by a defect of species $s^\prime$ at a relative position $\x$.

The number of transitions of species $s$ with an energy shift $\omega$ is given by
\begin{equation}
N^s(\omega) = \sum\limits_{i} \delta(\omega - \Delta E^s(\vec{R}_i)) = \int d\vec{x}\, n^{s}(\vec{x})\, \delta(\omega - \Delta E^{s}(\x)) = \int d\vec{x}\, n^{s}(\vec{x})\int\frac{d t}{2\pi}{\rm e}^{\ts i(\omega -\Delta E^s(\x))t}.
\end{equation}
After averaging over the positions of all the defects, one gets
\begin{equation}
    \overline{N^s(\omega)} = \bar{n}^s V \int\frac{dt}{2\pi}{\rm e}^{\ts i t \bigl(\omega - \E^{ss}(0)\bigr)}\, {\rm e}^{\ts -i  \mathcal{S}^s(t)}\label{line_shape}
\end{equation}
where $-i\mathcal{S}^s(t)$ is the characteristic exponent given by
\begin{align}
    \mathcal{S}^s(t) &= \sum\limits_{s^\prime} \bar{n}^{s^\prime} S^{ss^\prime}(t),\\
    -iS^{ss^\prime}(t) &= \int d\y\,\left({\rm e}^{\ts -i t\E^{ss^\prime}(\y)} -1 \right).\label{S(t)}
\end{align}
The value $\E^{ss}(0)$ is the self-action of the defect which should be interpreted as a phenomenological constant which cannot be determined within our analysis. It is responsible for the difference of the bare transition frequencies of defects of different species. Importantly, this constant depends only on the species of the defect, but not on the concentration, therefore, does not affect the clock performance. We will treat $\E^{ss}(0)$ as the position of the center of the line in the limit of zero $Th$ doping in the subsequent analysis. It is also important to mention that $\mathcal{S}^s(t) = \sum\limits_{s^\prime} \bar{n}^{s^\prime} S^{ss^\prime}(t)$ due to the statistical independence of the positions of different defects. As a result, the overall line shape is a convolution of the line shapes obtained by taking into account each of the defect species. Therefore, we can study the influence of each species separately.

\subsection{Electric disorder}
The ''macroscopic'' electric field disruption $\delta\vec{E}(\x)$ produced by defects of species $s^\prime$, smooth at a scale $a \ll \bar{n}^{1/3}$), changes the transition energy of a nucleus within a defect of type $s$ by
\begin{eqnarray}
    \E^{s{s^\prime}}(\x) = \left\{
\begin{matrix}
-\vec{\mathcal{D}}^s \delta\vec{E}^{{s^\prime}}(\x) & \text{for an NCS target}\\
- \frac{1}{6}\mathcal{Q}^s_{ab} \partial_a \delta E_b^{{s^\prime}}(\x) & \text{for a CS target}
\end{matrix}
    \right.\label{energy_shift_electric}
\end{eqnarray}
in the leading order in $\bar{n}^{1/3}a$ which follows from \cref{noncentrosymmetric_EFG,centrosymmetric_EFG}. Here $\vec{\mathcal{D}}^s$ is a vector with a dimension of a dipole moment representing the change in the energy of the nuclear transition within a defect of species $s$ upon exposing the whole crystal to a $macroscopic$ field given by 
\begin{equation}
    {\mathcal{D}}^s_c = \frac{1}{6}\Delta Q_{ab} R_{abc}^s \sim (1-\gamma_\infty)Q/a.\label{nuclear_dipole}
\end{equation}
and $\mathcal{Q}^s_{ab}$ is the effective quadrupole coupling to the $macroscopic$ field given by
\begin{equation}
    \mathcal{Q}^s_{cd} = \Delta Q_{ab}\kappa^s_{abcd} \sim (1-\gamma_{\infty})Q.
\end{equation}
Both the character of the electric disorder and the symmetry of a target defect are important for the resulting line shape.

\subsubsection{Monopolar disorder and NCS target}
Fluctuating electric fields produced by charged disorder affecting an NCS target yield
\begin{equation}
    \E^{ss^\prime}(\x) = - \frac{e^{s^{\prime}}\vec{\mathcal{D}}^s \hat{\x}}{\varepsilon|\x|^2}
\end{equation}
which results into
\begin{equation}
    -iS^{ss^\prime}(t) = -(e|\vec{\mathcal{D}}^s|)^{3/2} \pi |t|^{3/2},\label{Holtsmark}
\end{equation}
characteristic of a Holtsmark distribution used to describe fluctuating field in plasma. It belongs to a family of symmetric $\alpha$-stable distributions with $\alpha = 3/2$. The resulting line shape scales as $\omega^{-5/2}$ at large $\omega$ while the width of the peak scales as $ (\bar{n}^Q)^{2/3}$.  There is no shift of the center of the line due to $\E^{ss^\prime}(-\x) = -\E^{ss^\prime}(\x)$. The obtained line shape contradicts the experimentally observed $\bar{n}$ scaling of the linewidth and negates a possibility of a macroscopic number of charged defects. This implies that if defects with not enough fluorine ions nearby are present, the excess charge is compensated by trapped electrons, effectively making thorium $2+$ or $3+$ charged. 

\subsubsection{Dipolar disorder and NCS target}
For dipolar defects
\begin{eqnarray}
    \E^{ss^\prime}(\x) = -{\mathcal{D}}^s_a {d}^{s^\prime}_b\frac{3 \hat{x}_a \hat{x}_b - \delta_{ab}}{\varepsilon|\x|^3},
\end{eqnarray}
\begin{eqnarray}
    -iS^{ss^\prime}(t) = -C\frac{\pi|\vec{\mathcal{D}^s}||\vec{d^{s^\prime}}|}{6\varepsilon}|t|
\end{eqnarray}
with $C$ being a positive even dimensionless constant of order $10$ dependent on the angle between $\vec{\mathcal{D}}^s$ and $\vec{d}^{s^\prime}$ (see App.\ref{App:Line_shapes}). The resulting line shape is Lorentzian with $\Gamma = \bar{n}^{s^\prime} C{\pi|\vec{\mathcal{D}^s}||\vec{d^{s^\prime}}|}/{6}\sim \bar{n} (1-\gamma_{\infty})\frac{\pi C}{6\varepsilon}Qe\sim 6$kHz at $\bar{n} = 10^{18} cm^{-3}$ which is the same order of magnitude as the experimental values of \cite{li2026origin,ooi2026frequency}. The integral (\ref{S(t)}) has an imaginary part (responsible for $\delta\omega$), however, a summation over all orientations of $\vec{d}^{s^\prime}$ cancels it identically due to $\E^{ss^\prime}(\x)$ changing sign upon substitution $\vec{d}^{s^\prime} \rightarrow -\vec{d}^{s^\prime}$.

\subsubsection{Dipolar disorder and CS target}
Using \cref{centrosymmetric_EFG,DeltaE} yields
\begin{eqnarray}
    \E^{ss^\prime}(\x) = -\frac{1}{6}\mathcal{Q}^s_{ab}\frac{(3\delta_{ab}\hat{x}_c + 3 \delta_{bc}\hat{x}_a + 3 \delta_{ca}\hat{x}_b) - 15\hat{x}_a \hat{x}_b \hat{x}_c}{\varepsilon|\x|4}d^{s^\prime}_c  =  (1-\gamma_{\infty})\frac{Q \zeta(\Omega)\, |\vec{d}^{s^\prime}|}{\varepsilon|\x|^4}
\end{eqnarray}
With a dimensionless function $\zeta(\Omega)$ with odd parity. 
\begin{eqnarray}
    -iS^{ss^\prime}(t) = -H|Q\vec{d}^{s^\prime}|^{3/4}|t|^{3/4}
\end{eqnarray}
with a dimensionless constant $H$ specified in App.\ref{App:Line_shapes}. The resulting line is given by a symmetric $\alpha$-stable distribution with $\alpha=3/4$. The linewidth (as well as the peak height) scales as $\Gamma \propto({\bar{n}^{s^\prime}})^{4/3}$ while at large $\omega$ $\overline{N^s(\omega)} \propto |\omega|^{-7/4}$. The frequency shift $\delta\omega$ vanishes again as the result of $\E^{ss^\prime}(\x)$ changing sign upon substitution $\vec{d}^{s^\prime} \rightarrow -\vec{d}^{s^\prime}$. It is important to keep in mind that at small $\bar{n}$ this scaling is unobservable because the elastic contribution takes over which will be shown below. In any case, the smallness of electric contribution at small $\bar{n}$ suggests that $O_{4v}$-centers have narrower lines than other defect types.

\subsection{Elastic contribution}
For the elastic contribution, combining \cref{strain,DeltaE} yields
\begin{eqnarray}
    \E^{ss^\prime}(\x) = -\mathcal{P}^s_{ab}\epsilon^{s^\prime}_{ab}(\x)\label{energy_shift_elastic}
\end{eqnarray}
with $\epsilon_{ab}(\x)\propto|\x|^{-3}$ given by \eqref{strain_EFG} and
\begin{eqnarray}
    \mathcal{P}^s_{ab} = \frac{1}{6}Q_{cd}\Xi^s_{cdab} \sim (1-\gamma_\infty)Qe/a^3
\end{eqnarray}
representing the response of the nucleus within a defect to uniform external stress. The dependence on the distance is the same as for the NCS dipolar case, as such, the integration again yields a Lorentzian curve characterized by
\begin{eqnarray}
    -iS^{s s^\prime}(t) = -\Gamma|t| - i\delta\omega \, t
\end{eqnarray}
with constants $\Gamma,\delta\omega \sim (1-\gamma_\infty)Qe\delta v/a^3$ specified in App.(\ref{App:Line_shapes}). Even though the proportionality constant cannot be found without knowing $\Xi^s_{abcd}$, an additional factor $\delta v/a^3 \sim 10^{-1}$ (compared to the electric dipole $\Gamma$) implies that the elastic contribution is potentially about an order of magnitude smaller.  Here the transition frequency shift $\delta\omega$ survives averaging over all defect orientations and positions. Therefore, the tensor $\mathcal{P}_{ab}^s$ is responsible not only for the line's broadening and sensitivity of its center to external stress (including pressure), but also for the sensitivity of the line center frequency to concentration fluctuations.

The results of this section are summarized in \cref{TAB:linewidth_scaling}.

\begin{table}[h]
\caption{Scaling of the inhomogeneous linewidth $\Gamma$ with thorium concentration $\bar n$. $\bar{n}^{2/3}$ scaling corresponds to a Holtsmark line profile, $\bar{n}$ to a Lorentzian profile and $\bar{n}^{4/3}$ scaling dwarfed by the elastic contribution at small $\bar{n}$.}
\label{tab:scaling}
\begin{tabular}{lccc}
\toprule
 & \multicolumn{3}{c}{Source of disorder} \\
\cmidrule(l){2-4}
Th site & Charges & Electric dipoles & Elastic dipoles \\
\cmidrule(lr){2-2}\cmidrule(lr){3-3}\cmidrule(l){4-4}
Non-centrosymmetric ($O_{3v}$, $C_{3v}$, $D$,...) & $\bar n^{2/3}$ & $\bar n$       & $\bar n$ \\
Centrosymmetric ($O_{4v}$)                   & $\bar n$       & $\bar n^{4/3}$ & $\bar n$ \\
\bottomrule
\end{tabular}\label{TAB:linewidth_scaling}
\end{table}

\section{LQSE and Symmetry-Dependent Line Splitting in External Fields}
\label{sec:external}

Applying external electric field or stress allows one to directly influence the EFG inside the crystal, thus, altering the nuclear transition energy. We denote this effect, linear in the leading order, the Linear quadrupole Stark effect (LQSE). Defects of different orientations acquire different shifts which leads to a splitting of each nuclear transition line into up to $g$ ($g$ being the number of possible orientations) sublines, allowing one to obtain additional information about the target defect. The number of sublines is smaller than $g$ for particular symmetric directions, e.g. rotation axes. LQSE splitting becomes observable when the magnitude of the external field matches the fluctuating field caused by the defects, 
\begin{eqnarray}
    |\vec{E}^{ext}| \sim g \sqrt{\langle \delta \vec{E}^2\rangle} \sim g\bar{n}ea.\label{simple_observability_criterion}
\end{eqnarray}
This effect requires the external perturbation to cause a splitting larger than the inhomogeneous broadening which falls linearly with $\bar{n}$ until $\Gamma$ saturates at a value $\Gamma_0$ caused by non-thorium defects. A more detailed analysis along with estimates will be elaborated below.

\subsection{eLQSE}
First, we will discuss non-centrosymmetric defects (such as $O_{3v}$- or $D$-centers), 
whose transition energy change is described by the effective dipole vector $\vec{\mathcal{D}}^s$, see Eqs.~\eqref{noncentrosymmetric_EFG}, \eqref{DeltaE}, and \eqref{energy_shift_electric}. All such defects can assume multiple orientations with equal probabilities, each contributing to the same spectral line.

An external field $\vec{E}^{\text{ext}}$ yields a constant, orientation-dependent energy shift
\begin{equation}
    \Delta E^s = 
- (\vec{\mathcal{D}}^s, \vec{E}^{\text{ext}}).\label{eLQSE}
\end{equation}
As a result, the line splits into up to $g$ sublines, depending on the direction of $\vec{E}^{ext}$.
In order to see this splitting, one needs to apply sufficiently large fields to make the sublines discernible, i.e., the distance between the sublines must be at least of order $\Gamma$,
\begin{equation}
    \frac{2}{g} |\vec{D}| \, |\vec{E}^{\text{ext}}| \ge \Gamma \Leftrightarrow 
    |\vec{E}^{\text{ext}}| \ge C \pi \bar{n} d \sim 10^7 \text{ V/m}
\end{equation}
for O$_{3v}$ at $\bar{n} = 10^{18}$cm$^{-3}$ with the external field applied normally to the crystal's surface. This large value is achievable in experiment and is an order of magnitude smaller than the breakdown field \cite{kyung2003properties}, however, it is much more realistic to observe this splitting in higher purity crystals with $\bar{n}_{Th} \sim 10^{17}$ and lower.


A centrosymmetric target defect, such as $O_{4v}$, has $\vec{\mathcal{D}} = 0$ and will exhibit no splitting, which allows one to distinguish it from the $C_{3v}$ center despite both having axially symmetric EFG. The possibility to extract $g$ allows to differentiate between dipole defects. Furthermore, the directions of $\vec{\mathcal{D}}$ provide additional information. For an $O_{3v}$ center $\vec{\mathcal{D}}$ are aligned along the 12 face diagonals of the cube, for C$_{3v}$ the orientations align with one of the $8$ main diagonals. Most other dipole defects, including the vast majority of the charge compensated $D$ center configurations, are aligned differently, see \cref{Tab:DefectSymmetries}.

\subsection{sLQSE}
Another way to obtain additional information about the target defect symmetry is by applying external stress $\sigma^{ext}_{ab}$ related to the strain through the elasticity tensor $C_{abcd}\sim K$ as $\sigma_{ab}^{ext} = C_{abcd}\epsilon^{ext}_{cd}$ and, thus, to the transition energy shift as
\begin{eqnarray}
    \Delta E^s = - \mathcal{P}^s_{ab}\epsilon^{ext}_{ab}.\label{sLQSE}
\end{eqnarray}
Again, the line must split into sublines whose number this time is $g$ for a centrosymmetric species and $g/2$ for a non-centrosymmetric species due to the opposite orientations having the same $\mathcal{P}^s_{ab}$. In addition to $g$, it is in principle possible to find all principal axes of $\mathcal{P}^s_{ab}$, obtaining an additional piece of information that would allow to distinguish, for example, $D_s$ with (001) mirror plane and $O^{1-2}$ type defects. The necessary stress must be of order 
\begin{equation}
    \frac{2}{g}|\mathcal{P}_{ab}\epsilon^{ext}_{ab}| \geq \Gamma \Rightarrow \sigma \geq K \frac{C \pi g}{12}{\bar{n}_{Th}}/{n_{ca}} \sim 80 \text{ MPa}
\end{equation}
at $\bar{n} = 10^{18}$ cm$^{-3}$ (here we assumed that the broadening is caused mainly by the electric contribution). This value is higher than the Apparent Elastic Limit of $\sim 36.5$MPa (the value taken from \cite{Crystran_CaF2}). Therefore, the elastic splitting can be observed without damaging the crystal only in exceptionally high-purity crystals. One can notice that only this kind of measurement provides direct access to centrosymmetric defects. Knowing $\mathcal{P}^s_{ab}$ allows one to calculate the line center sensitivity to concentration exactly (in the leading order in $\bar{n}^{1/3}a$). 

Finally, the same criterion of the observability of splitting in external fields (see Eq.(\ref{simple_observability_criterion})) essentially means that one needs to apply external field or stress that cause a change of local field comparable to that caused by the defects. Thus, the same criterion would apply to the transitions between bound electron states which are similarly broadened by the disorder. In CaF$_2$, the linear shift in the electron transition spectrum in Ce$^{3+}$ ions was observed in \cite{kaplyanskii1965pseudo,Kaplyanskii1967Noncubic}. Linear splitting under elastic deformation was studied in \cite{arkhipov_vinokurov_pominov_rodionova_stolov_1984}. These experimental studies indicate the observability of both eLQSE and sLQSE splitting in real crystals exposed to similar conditions, even though our rough estimates appear restrictive.

\section{Discussion and outlook}
\label{sec:discussion}

We developed a microscopic theory of the nuclear resonance line splitting and broadening in the presence of various types of disorder -- charged, dipole and elastic -- and in external fields, taking into account the symmetry of the defect. Most studies on the defect assignment in $Th$ doped $CaF_2$ are focused on numeric calculations in order to find the most energetically favourable configurations. In contrast, we focus on the differences between the line shapes and splittings in external fields, which depend solely on the local symmetry of the target $Th$ nucleus and, thus, provide a way to experimentally access the symmetry.

In a crystal exposed to external electric field or stress, the nuclear multiplet exhibits LQSE and splits further into several lines, depending on the number $g$ of possible orientations of the target species according to Eqs.(\ref{eLQSE}) and (\ref{sLQSE}). Measurements of these splittings allow one to extract $g$, orientations of $\mathcal{\vec{D}}^s$ and all the main axes of the second-rank tensor $\mathcal{P}^s_{ab}$, which further facilitates differentiation between defect species. All the considered defect species (which include all the energetically favorable defects proposed by numerical simulation studies) with their symmetries and their symmetry-related measurable properties are listed in Table~\ref{Tab:DefectSymmetries}. It is easy to see, virtually all of them may be distinguished by the proposed measurements, with a possible exception of $O_{3v}$ and $D_{2v}$ discussed later.

\begin{table*}[t]
\caption{Symmetry and orientational properties of thorium defects.
The point group and the number of symmetry-equivalent orientations
$g$ is given at the location of the Th nucleus. Directions are given in the cubic crystal frame. For an axial
electric field gradient (EFG), only the unique principal axis is
listed. For a biaxial EFG, all three principal axes are listed
when known. The possible nearest interstitial $D$-center variations are listed along with the number of possible non-equivalent Th environments of the same symmetry. In each class, some environments are symmetric with respect to interchanging Th, some are not.}
\label{tab:th-defect-symmetry}
\centering
\small
\setlength{\tabcolsep}{4pt}
\renewcommand{\arraystretch}{1.2}
\begin{tabular}{@{}c l c c r l l l@{}}
\toprule
Spatial & Defect & Point & Inversion & $g$
  & Dipole & EFG principal & EFG \\
 structure &   name     & group & symmetry  &
  & direction & axes & symmetry \\
\midrule

\ThSingle{%
  \ThFArm{(0,0)}{(0,4)}
  \ThFArm{(0,0)}{(4,0)}
}
& $O_{3v}$ & $C_{2v}$ & No & 12
& $[011]$ & $[011], [01\bar{1}], [100]$ & Biaxial  \\

\ThSingle{%
  \ThFArm{(0,0)}{(0,3.5)}
  \ThFArm{(0,0)}{(0,-3.5)}
}
& $O_{4v}$ & $D_{4h}$ & Yes & 3
& --- & $[001]$ & Axial \\

\ThSingle{%
  \ThFArm{(0,0)}{(0,4)}
  \ThFArm{(0,0)}{(4,0)}
  \ThFArm{(0,0)}{(-1.0,-2.0)}
  \ThVFArm{(0,0)}{(1.5,1.0)}
}
& $C_{3v}$ & $C_{3v}$ & No & 8
& $[111]$ & $[111]$ & Axial \\

\ThSketch{%
  \ThFArm{(0,0)}{(0,3.5)}
  \ThFArm{(0,0)}{(3.5,-1.7)}
  \ThSite{(0,0)}
  \ThFArm{(7,0)}{(7,3.5)}
  \ThFArm{(7,0)}{(9.8,2.4)}
  \ThSite{(7,0)}
}
& {$O^{1-2}_{obtuse}$, $O^{1-2}_{acute}$}
& $C_s$ & No & $24, 24$
& Unaligned & \shortstack[l]{$[1\bar{1}0]$, two\\unaligned axes} & Biaxial \\

\ThSingle{}
& $O_h$ & $O_h$ & Yes & 1
& --- & --- & Zero EFG \\

\ThSingle{\ThFArm{(0,0)}{(0,3.5)}}
& $O^1$ & $C_{4v}$ & No & 6
& $[001]$ & $[001]$ & Axial \\

\ThSketch{%
  \ThCaArm{(0,0)}{(4.6,-2.2)}
  \ThSite{(0,0)}
}
& $O$--$V_{\mathrm{Ca}}$ & $C_{2v}$ & No & 12
& $[110]$ & $[110], [001], [1\bar{1}0]$ & Biaxial \\

\midrule

\ThSketch{%
  \ThCaArm{(0,0)}{(4.6,-2.2)}
  \ThFArm{(0,0)}{(0,3.1)}
  \ThFArm{(0,0)}{(0,-3.1)}
  \ThFArm{(0,0)}{(3.1,0)}
  \ThFArm{(4.6,-2.2)}{(3.1,0)}
  \ThFArm{(4.6,-2.2)}{(1.4,-2.2)}
  \ThFArm{(0,0)}{(1.4,-2.2)}
  \ThSite{(0,0)}\ThSite{(4.6,-2.2)}
}
& \shortstack[l]{$D_{2v}$ \\(10 env.)} & $C_{2v}$ & No & 12
& $[110]$ & $[110], [1\bar{1}0], [001]$ & Biaxial \\

\ThSketch{%
  \ThCaArm{(0,0)}{(4,-1.7)}
  \ThFArm{(0,0)}{(-3.1,0)}
  \ThFArm{(0,0)}{(0,3.1)}
  \ThFArm{(0,0)}{(-1.3,2.0)}
  \ThFArm{(4,-1.7)}{(4,-4.8)}
  \ThSite{(0,0)}\ThSite{(4,-1.7)}
  \ThCaArm{(8,0)}{(11.5,-1.2)}
  \ThFArm{(8,0)}{(5.5,0)}
  \ThFArm{(8,0)}{(8,2.6)}
  \ThFArm{(8,0)}{(8,-2.5)}
  \ThFArm{(11.5,-1.2)}{(14.1,-1.2)}
  \ThSite{(8,0)}\ThSite{(11.5,-1.2)}
}
& \shortstack[l]{$D_s$ \\(24 env.)} & \shortstack[c]{$C_s$ \\ $(001)$ or $(01\bar{1})$}& No & 24
& Unaligned
& \shortstack[l]{$[001]$ or $[01\bar{1}]$,\\two unaligned axes}
& Biaxial \\

\ThSketch{%
  \ThCaArm{(0,0)}{(4,-1.8)}
  \ThFArm{(0,0)}{(-3,0)}
  \ThFArm{(0,0)}{(0,3)}
  \ThFArm{(4,-1.8)}{(4,1.2)}
  \ThFArm{(4,-1.8)}{(7,-1.8)}
  \ThSite{(0,0)}\ThSite{(4,-1.8)}
}
& \shortstack[l]{$D_1$ \\ (38 env.)} & $C_1$ & No & 48 & Unaligned & Three unaligned axes & Biaxial \\
\ThSketch{%
  \ThCaArm{(0,0)}{(7,2)}
  \ThFArm{(0,0)}{(0,4)}
  \ThFArm{(0,0)}{(4,0)}
  \ThFArm{(0,0)}{(-1.0,-2.0)}
  \ThVFArm{(0,0)}{(1.5,1.0)}
  \ThFArm{(7,2)}{(3,2)}
  \ThFArm{(7,2)}{(7,-2)}
  \ThFArm{(7,2)}{(8,4)}
  \ThVFArm{(7,2)}{(5.5,1)}
  \ThSite{(0,0)}
  \ThSite{(7,2)}
}
& $D_{211}$ & $C_s$ $(01\bar{1})$& No & 24 & Unaligned & \shortstack[l]{$[01\bar{1}]$,\\two unaligned axes} & Biaxial \\

\bottomrule
\end{tabular}\label{Tab:DefectSymmetries}
\end{table*}

Motivated by the experimental observation of the $O$-center with no quadrupolar splitting (therefore, supposedly, no local charge compensation by $F^-$, see \cref{fig:O_h}), we explored the possibility of the crystal having charged defects whose charge is compensated non-locally and found that it leads to a spectral line defined by Holtsmark distribution \eqref{Holtsmark} with the linewidth scaling as $\bar{n}^{2/3}$. This result contrasts with the reported Lorentzian line shapes, and more conclusively, with the $\Gamma \propto \bar{n}$ scaling and, therefore, favors local charge compensation by trapped electrons instead which would leave Th effectively in a $2+$ state. This contradicts the conclusions of the XAFS study \cite{takatori2025characterization} where thorium was found to be exclusively in a $4+$ state.  The $2+$ charge state would also open a possibility of decay through bound electron states and potentially lower the nuclear excited state lifetime. Current experiments \cite{hiraki2026laser} state that the lifetimes of the nuclear states are similar in all the defects and are approximately equal to $630$s. Another interesting contradiction regarding the $O$-center is that its line shape must be a doublet \cite{derevianko2026disorder} -- a consequence of the fact that the nucleus aligns with the main EFG axis with the highest field gradient (in this case set by other defects) and that the probability density for it to be close to the other two tends to zero  -- which contrasts with the observed line shape with a single peak. These numerous contradictions disfavor the configuration \cref{fig:O_h} with no compensating $F^-$ around, pointing at a different way to have a local cubic symmetry, possibly, the dynamic averaging between different orientations of a locally charge compensated defect considered in \cite{wang2026identificationthoriumdefectsites}. Such a dynamic averaging is possible at room temperature if the potential barrier separating the two adjacent orientations is small enough. This mechanism is easy to verify experimentally. The probability to cross the potential barrier falls exponentially as the temperature is lowered, so at lower temperatures (around $150$K, according to \cite{wang2026identificationthoriumdefectsites}) the defect is effectively frozen in one orientation, and the quadrupole splitting returns. This scenario seems to have been confirmed by a recent experiment \cite{pimon2026thermalcollapsedynamicalnarrowing}, where an axially symmetric EFG was measured, pointing at $C_{3v}$ center. An LQSE measurement will allow unambiguous identification of this defect.

For a more realistic case of dipole disorder, we considered the effect caused by random dipolar electric fields and random displacements due to the defect insertions. Both mechanisms produce Lorentzian line profiles due to a similar $|\x|^{-3}$ scaling of the induced EFG disruption yielding $\Gamma \propto \bar{n}$, however, only the elastic contribution turned out to induce a concentration-dependent shift of the line center $\delta\omega \propto \bar{n}$. As these shifts were not reported in the literature \cite{ooi2026frequency}, it suggests that the electric mechanism should provide a somewhat larger contribution. In centrosymmetric defects, the electric disorder affects the local EFG tensor weakly, so that its contribution falls off proportionally to $\bar{n}^{4/3}$ upon lowering concentration, effectively eliminating it at small $\bar{n}$. This observation suggests that $O_{4v}$-centers (also found to be stable, though, with a significantly higher formation energy than $O_{3v}$-centers \cite{rehn2026defect}) or higher-number centrosymmetric thorium clusters should constitute a better target defect species for a nuclear clock due to their suppressed (by $\bar{n}^{1/3}a$) sensitivity to electric field disorder, provided that they are present in a sufficient quantity.

The $O_{3v}$-$D_{2v}$ pair requires special attention since all their symmetry properties coincide. Among all the 210 possibilities for nearest-neighbour interstitial compensation for the $D$-center, only 10 have the symmetry of $O_{3v}$ -- the maximal symmetry for a thorium dimer. Among them, 8 are asymmetric with respect to swapping the two $Th$ ions, therefore, produce two distinct sets of lines and are seen as two distinct biaxial defects with exactly the same concentrations, a situation not reported in the literature. The 2 remaining entirely symmetric configurations leave both interstitial positions between $Th$ ions empty which, at a first glance, should result in an energy cost compared to their counterparts.
Numerical studies on thorium dimer charge compensation schemes again do not agree. A recent study \cite{li2026th4ionclusterstructures} finds exceptionally small energy differences of order $0.004eV$ between several distinct configurations which should lead to similar populations even at room temperature. Another recent study \cite{wang2026identificationthoriumdefectsites} finds a specific $3$-nearest neighbour thorium dimer (called $D_{211}$ with $g=24$) to be low in energy and by far most populated at annealing temperatures. Overall, due to a sheer number of possible compensation options, it is likely that there will be more than one low-energy compensation scheme visible in experiment at a similar intensity. It is also extremely likely that they will either be of lower symmetry and have $g=24$ or $48$, or leave the two $Th$ ions in different environments, thus, producing pairs of line families with similar intensities -- in contrast with the experimental observations of a single dominant biaxial defect. On the other hand, such a pair may be responsible for sites 3 and 4 from \cite{hiraki2026laser}. The $D_{211}$ defect from \cite{wang2026identificationthoriumdefectsites} can be distinguished from $O_{3v}$ by $g$. Its symmetry is the same as that of the $D_s$ defect with a $(01\bar{1})$ mirror plane, thus, they cannot de distinguished by symmetry alone. All the arguments above mean that if LQSE measurements on site 2 from \cite{hiraki2026laser} yield $g=12$, then the possible candidates are O$_{3v}$ (suspected to be an unstable configuration decaying into C$_{3v}$ by \cite{wang2026identificationthoriumdefectsites}) and 2 configurations of D$_{2v}$ (with a possibility of more loose dimers); and if $g$ turns out to be $24$, it must be either the acute or obtuse variation of O$^{1-2}$, one of the few $D_s$ configurations with a $(01\bar{1})$ mirror plane or $D_{211}$. 

To summarize, our analysis provides a comprehensive treatment of inhomogeneous broadening and show that both point symmetry of the target defect and the type of disorder influence the line shape and the concentration scaling, see \cref{TAB:linewidth_scaling}. We exclude the possibility of a macroscopic number of charged defects for which we predict Holtsmark line shapes and $\bar{n}^{2/3}$ concentration scaling contradicting the experimentally observed Lorentzian line profile with $
\Gamma \propto \bar{n}$ which instead favor locally compensated defects. We show that centrosymmetric defects (O$_{4v}$) are weakly affected by electric field noise and thus should have smaller inhomogeneous broadening, making them attractive candidates for a nuclear clock. 
We propose an experiment measuring the nuclear transition line under external electric field and stress which lead to LQSE and cause orientation dependent splitting, providing extensive information about the defect symmetry and allowing to discriminate between most of the defect types proposed in literature (see \cref{tab:th-defect-symmetry} listing the symmetry properties available in the LQSE splitting measurements). The values of the splitting directly measure the line sensitivity to the two distinct types of perturbations, electric and elastic, the latter also being responsible for the line center sensitivity to concentration variations. 

\begin{acknowledgments}
We thank Denis N. Karimov for helpful discussions on the specifics of crystal growth.

\end{acknowledgments}

\appendix

\section{Properties of $^{229}$Th nucleus}\label{App:Th_nucleus}

The $^{229}$Th nucleus contains 90 protons and 139 neutrons; one of these neutrons is unpaired, while the remaining nucleons form the nuclear core. This core is deformed and shaped like an ellipsoid, elongated along its axis of symmetry. The orbital motion of the unpaired neutron largely determines the properties of the nuclear states. The ground state and the metastable state of the thorium-229 nucleus serve as the bandheads for rotational bands with $K=5/2$ and $K=3/2$, respectively. In Nilsson notation, these correspond to the levels $5/2^+[633]$ and $3/2^+[631]$. They differ in the projection of the unpaired neutron's orbital angular momentum onto the core's symmetry axis, as well as in the orientation of its spin relative to that axis.

A deformed nucleus possesses a quadrupole moment that differs between its ground and isomeric states. Based on calculations \cite{porsev2021precision} and experimental measurements \cite{zhang2024frequency}, the spectroscopic electric quadrupole moments are as follows: $Q_{g}=3.11\,$e~b, $Q_{is}=1.77\,$e~b. The mean-square charge radius also changes upon transition to the isomeric state from $r_{g}=5.7557\,$fm by $\langle r_{g}^{2}-r_{is}^{2}\rangle=-0.0105\,$fm$^{2}$. When a nucleus is placed in an electric field—for example, the field of a crystal lattice—its energy levels shift (isomeric monopole shift) and split, depending on the absolute value of the projection of the nuclear spin (as represented by the first and second terms in the formula~\ref{eq:Efield_int}):
\begin{equation}
\Delta E = -\frac{1}{6} Z e r_q^2 \cdot \operatorname{div} \vec{E} - \frac{1}{6} Q_{ab} \partial_a E_b
\label{eq:Efield_int}
\end{equation}
where $r_q$ - mean-square charge radius of the state, $\operatorname{div} \vec{E}=4\pi\rho$, $\rho$ - the charge density, $Q_{ab}$ - the quadrupole moment tensor, $\partial_a E_b$ - the field gradient tensor.
The energy of the levels in the case of quadrupole splitting is described by:
\begin{equation}
\Delta E_Q = \frac{e Q V_{zz}}{4 I (2I - 1)} \left( 3 I_z^2 - I(I + 1) + \eta (I_x^2 - I_y^2) \right)
\label{eq:quadrupolar_int}
\end{equation}
where $V_{zz}$ — the principal component of the EFG tensor at the position of the nucleus, $I$ — nuclear spin (quantum number),
$I_z, I_x, I_y$ — operators for the projections of the nuclear spin onto the corresponding axes,
$\eta$ - the asymmetry parameter of the EFG.

\section{Elastic deformations by a point defect}\label{App:Elatsic}
Following \cite{clouet2018elastic}, one can express displacements caused by a point defect in the long-range limit through the elastic Green's function $G_{ab}(\x)$ which equals
\begin{eqnarray}
    G_{ab}(\x) = \frac{g_{ab}(\hat{\x})}{K|\x|},
\end{eqnarray}
where $g_{ab}(\hat{\x})$ is an even dimensionless function of the direction. There is no close-form analytic expression for $g_{ab}$, however, it may be found numerically. Introducing the defect's elastic dipole tensor  $P_{ab}$, one has
\begin{eqnarray}
    u_a(\x) = -\partial_{c} G_{ab}(\x) P_{bc} = \frac{h_{abc}(\hat{\x})}{K|\x|^2}P_{bc}
\end{eqnarray}
and
\begin{eqnarray}
    \epsilon_{ab}(\x) = \frac{1}{2}(\partial_a u_b + \partial_b u_a) = -\frac{1}{2}\left(
    \partial_b\partial_d G_{ac}(\x) +\partial_a\partial_d G_{bc}(\x)
    \right)P_{cd} = \frac{l_{abcd}(\hat{\x})}{K|\x|^3}P_{cd}.
\end{eqnarray}
these  equations define the dimensionless tensor $l_{abcd}(\hat{\x})$ used in our analysis.

\section{Line shapes}\label{App:Line_shapes}
\subsection{Charged disorder effect on an NCS target}
In the presence of isolated $4+$ thorium defects with no fluorines nearby and no bound electrons, the charge compensation is achieved by distant fluorine ions, and a non-centrosymmetric target has
\begin{equation}
     \overline{N^s(\omega)} = \bar{n}^s V \int\frac{dt}{2\pi}{\rm e}^{\ts i \omega t + \bar{n}^Q\int d\x\left(
     {\rm e}^{2i te\vec{D}^{s}\x/|\x|^3} + 2{\rm e}^{-i te\vec{D}^{s}\x/|\x|^3} -3
     \right)}.
\end{equation}
The functional dependence of $S^s(t)$ is mainly determined by the power $\E(\x) \propto |\x|^{-2}$. Introducing the angular part $\psi(\Omega)$, in this case given by $\psi(\hat{\x}) = \vec{D}{\hat{\x}}/|\vec{D}|$ and performing the integration, we arrive at
\begin{equation}
    -iS^{ss^\prime}(t) = \left(e|\vec{D}|\right)^{3/2}\left(
    -A\,|t|^{3/2}\int d\Omega\, |\psi(\hat{\x})|^3 + i B\, t|t|^{1/2}\int d\Omega\,\psi(\hat{\x})|\psi(\hat{\x})|^{1/2}
    \right)\label{Eq.A2}
\end{equation}
with
\begin{equation}
    -A + iB = \frac{1}{2}\int\limits_0^\infty du\, u^{-5/2} \left(
    {\rm e}^{\ts 2iu} + 2\, {\rm e}^{\ts -iu} -3
    \right) = -\frac{2\sqrt{\pi}}{3}(2 + \sqrt{2}) - i \frac{2\sqrt{\pi}}{3}(2 - \sqrt{2}).
\end{equation}
The function $\psi(\hat{\x})$ is odd, so the second integral in \cref{Eq.A2} vanishes. As a result, the line shape described by \cref{Eq.A2} is symmetric with no concentration-dependent shift. Assuming any other overall-neutral distribution of charged defects with different charges only changes the values of $A,B$, but not the functional dependence on $t$.

\subsection{Dipole disorder and NCS target}\label{App:DipoleNCS}
\begin{eqnarray}
    -iS^{ss^\prime}(t) = \int d\x\, \left(
    {\rm e}^{\ts i t\vec{D}^s(3{\hat{\x}}(\vec{d^{s^\prime}}\hat{\x}) - \vec{d}^{s^\prime})/|\x|^3 - 1
    }
    \right) = \int\limits_{a}^{\infty} r^2 dr \int d\Omega\, \left({\rm e}^{\ts i t |\vec{D}^s||\vec{d}^{s^\prime}|\,\psi(\Omega)/r^3
    } - 1 \right)
\end{eqnarray}
with $\psi(\Omega) = \left(3(\vec{D}^s{\hat{\x}})(\vec{d}^{s^\prime}{\hat{\x}}) - \vec{D}^s\vec{d}^{s^\prime}\right)/|\vec{D}^s||\vec{d}^{s^\prime}|$. A straightforward integration along the lines of \cite{stoneham1969shapes} yields 

\begin{align}
- iS^{ss^\prime}(t) &= \int\limits_{ a}^{\infty}r^2 dr\,\int d\Omega\left( {\rm e}^{\ds i {tD^s d^{s^\prime}}\frac{\psi(\hat{\x})}{r^3}} - 1
\right) = \frac{1}{3}\int\limits_{0}^{a^{-3}} du \int d\Omega\,
\left( {\rm e}^{\ds i {tD^s d^{s^\prime}}{\psi(\hat{\x})}{u}} - 1
\right)\approx\nn\\
&\approx -\frac{1}{3}\int\limits_{0}^{\infty} du \int d\Omega \left(1 - \cos\bigl(
tD^s d^{s^\prime} \psi(\hat{\x}) u 
\bigr)\right)/u^2 + \frac{i}{3}\int\limits_0^{a^{-3}} du\int d\Omega \sin\bigl(t D^s d^{s^\prime} \psi(\hat{\x})\bigr)/u^2 \xrightarrow{a \rightarrow 0}\nn\\
& \xrightarrow{a \rightarrow 0}
-\frac{\pi |t| D^s d^{s^\prime}}{6}\int d\Omega  |\psi(\hat{\x})| + i\frac{ tD^s d^{s^\prime}}{3}\int d\Omega\,\psi(\hat{\x})
\left(
1 - \gamma_E - \log \Bigl(|\psi(\hat{\x})| tD^s d^{s^\prime} a^3\Bigr)
\right) = \nn\\
&=
-\frac{D^s d^{s^\prime}}{6}\left(\pi |t|
\int d\Omega\, |\psi(\hat{\x})| + 2 i t\int d\Omega\, \psi(\hat{\x})\log|\psi(\hat{\x})|
\right),
\end{align}
where $\int d\Omega\, \psi(\hat{\x}) = 0$ is taken into account. The resulting line is Lorentzian with a width $\Gamma = \bar{n}\frac{\pi C}{6}|\vec{D}||\vec{d}|$ and a displacement of the same order. However, after summing up the contributions from all the possible orientations of $\vec{d}$, the displacement of the line center vanishes. The constant $C = \int d\Omega\,|\psi(\hat{\x})|$ is a non-analytic positive even dimensionless function of $\vec{D}\vec{d}/Dd$ which equals $\frac{16 \pi}{3\sqrt{3}}$ for $\vec{D} \parallel \vec{d}$ and $8$ for $\vec{D} \perp \vec{d}$. The resulting linewidths require averaging this constant among all the possible orientations which results into slightly different value, for example, $\langle C\rangle \approx8.67756$ for O$_{3v}$.

\subsection{Dipole disorder and CS target}
\begin{eqnarray}
    \E^{ss^\prime}(\x) = -\frac{1}{6}Q_{ab}\kappa^s_{abcd}\frac{3\delta_{cd}\hat{x}_e + 3 \delta_{de}\hat{x}_c + 3 \delta_{ce}\hat{x}_d - 15\hat{x}_c\hat{x}_d \hat{x}_e}{\varepsilon|\x|^4}d^{s^\prime}_e  =  Q|\vec{d}|\zeta(\Omega)|\x|^4
\end{eqnarray}
with $\zeta^s(\Omega)$ incorporating all what remains besides the distance scaling and $\vec{d}^{s^\prime}$. As a result,
\begin{eqnarray}
    -iS^{ss^\prime}(t) = H|t Q\vec{d}^{s^\prime}|^{3/4}
\end{eqnarray}
with a dimensionless constant $H$ dependent on the orientations of both the target and source and given by
\begin{eqnarray}
    H = {\frac{\Gamma\left(\frac{1}{4}\right)\cos\left(\frac{3\pi}{8}\right)}{3}\int d\Omega\, |\zeta^s(\Omega)|^{3/4}}
\end{eqnarray}
\subsection{Elastic disorder}
\begin{eqnarray}
    \E^{s s^\prime}(\x) = - \mathcal{P}_{ab}^s \frac{l_{abcd}(\hat{x}) }{K|\x|^3}P_{cd}^{s^\prime} = -(1-\gamma_{\infty})\frac{Qe\delta v}{a^3}\frac{\xi(\hat{\x})}{|\x|^3}
\end{eqnarray}
with an even dimensionless function $\xi(\hat{\x})$ defined by the above equality. Repeating the calculations of App.\ref{App:DipoleNCS}, we have
\begin{eqnarray}
    S^{ss^\prime}(t) = -(1-\gamma_{\infty})\frac{Q e\delta v^{s^\prime}}{6a^3}\left(\pi |t|
\int d\Omega\, |\xi(\hat{\x})| + 2 i t\int d\Omega\, \xi(\hat{\x})\log|\xi(\hat{\x})|
\right).
\end{eqnarray}
The resulting line shape is Lorentzian with $\Gamma = (1-\gamma_{\infty})\frac{\pi Q e\delta v^{s^\prime}}{6a^3}\int d\Omega\, |\xi(\hat{\x})|$ and $\delta\omega$ having a similar scaling. For the elastic mechanism, the exact value of $\Gamma$ depends on the components of $\mathcal{P}^s_{ab}$ and cannot be easily found exactly without sLQSE measurements. The energy shifts by defects of different orientations do not cancel $\delta\omega$ out since $P^{s^\prime}_{ab}$ does not change sign upon inversion. The proportionality constant between $\Gamma$ and $\delta\omega$ is not determined by symmetry alone, similarly to $P_{ab}^{s\prime}$, so the line center sensitivity to concentration may vary significantly across defect species.

\bibliography{lib}

\end{document}